\documentclass[acs,prb,citeautoscript,superscriptaddress,nofootinbib,preprint]{revtex4-2}

\setcitestyle{super,comma,sort&compress}
\usepackage{graphicx}
\usepackage{amsfonts,amsmath,amssymb,amsthm}
\usepackage{epstopdf}
\usepackage{soul}
\usepackage{upgreek,xspace}
\usepackage{chngcntr}
\usepackage{float}
\usepackage[dvipsnames]{xcolor}
\usepackage{xr-hyper}
\makeatletter
\newcommand*{\addFileDependency}[1]{%
  \typeout{(#1)}
  \@addtofilelist{#1}
  \IfFileExists{#1}{}{\typeout{No file #1.}}
}
\makeatother

\usepackage[colorlinks,allcolors=blue]{hyperref}
\usepackage[version=3]{mhchem} %

\begin{document}

\title{Electron hydrodynamics in materials from first principles}

\author{Tommaso~Chiarotti}
\thanks{These authors contributed equally.}
\affiliation{Department of Applied Physics and Materials Science, California Institute of Technology, Pasadena, California 91125, USA.}

\author{Ina~M.~S{\o}rensen}
\thanks{These authors contributed equally.}
\affiliation{Department of Physics, California Institute of Technology, Pasadena, California 91125, USA.}

\author{Nitay~Ben~Shachar}
\affiliation{Department of Physics, California Institute of Technology, Pasadena, California 91125, USA.}

\author{John~E.~Sader}
\affiliation{Department of Applied Physics and Materials Science, California Institute of Technology, Pasadena, California 91125, USA.}
\affiliation{Lynn Booth and Kent Kresa Department of Aerospace, California Institute of Technology, Pasadena, California 91125, USA.}

\author{Marco~Bernardi}
\email{bmarco@caltech.edu}
\affiliation{Department of Applied Physics and Materials Science, California Institute of Technology, Pasadena, California 91125, USA.}
\affiliation{Department of Physics, California Institute of Technology, Pasadena, California 91125, USA.}

\maketitle

\textbf{
First-principles calculations have transformed the study of electronic transport in materials, yet they have focused largely on the Ohmic regime, where collisions relax the electron momentum. 
When momentum-conserving electron–electron ($e$$-$$e$) collisions dominate, electrons flow collectively as a viscous fluid, a regime described mainly through phenomenological models. Here we develop a first-principles theory of electron hydrodynamics that enables quantitative predictions of the viscosity tensor of crystals and its temperature dependence, while resolving the underlying scattering processes across bands and momentum space. 
To achieve this, we use Chapman–Enskog theory to derive a viscous Boltzmann transport equation, and identify a gauge-invariant hydrodynamic momentum, conserved in $e$$-$$e$ collisions, that removes ambiguities introduced by crystal momentum in periodic systems. 
For graphene, the viscosity predicted in the relaxation-time approximation agrees well with experiments. In phosphorene, we discover a viscosity anisotropy of nearly two orders of magnitude, arising primarily from the anisotropic electron mass, with a Reynolds number in the easy-flow direction greatly exceeding that of graphene.
By linking viscous electron flow to electronic structure, our approach enables microscopic interpretation of hydrodynamic experiments, provides parameters for device simulations, and opens a route to discover materials for directional and turbulent electron flow.\vspace{6pt}} %

Electronic transport in materials is governed by collisions that either relax or conserve electron momentum. When momentum-conserving electron–electron ($e$$-$$e$) collisions dominate over momentum-relaxing interactions with phonons, impurities, and other excitations, electrons can flow collectively as a viscous fluid.
Predicted by Gurzhi in the 1960s \cite{gurzhi_minimum_1963,gurzhi_hydrodynamic_1968}, this hydrodynamic regime has been observed primarily in clean two-dimensional materials, over temperature ranges where $e$$-$$e$ collisions are dominant. After early observations in semiconductor heterostructures~\cite{molenkamp_electron-electron-scattering-induced_1994,de_jong_hydrodynamic_1995}, experiments over the last decade have focused on graphene \cite{bandurin_negative_2016,crossno_observation_2016,krishna_kumar_superballistic_2017,berdyugin_measuring_2019,sulpizio_visualizing_2019,ku_imaging_2020,jenkins_imaging_2022,kumar_imaging_2022,krebs_imaging_2023,talanov_observation_2024,palm_observation_2024,zeng_quantitative_2024} and other materials, including layered delafossite metals  \cite{moll_evidence_2016,bachmann_directional_2022,baker_non-local_2023}, semimetals~\cite{gooth_thermal_2018,jaoui_departure_2018,vool_imaging_2021,aharon-steinberg_direct_2022}, and high-mobility two-dimensional electron gases~\cite{gusev_viscous_2018,keser_geometric_2021,ginzburg_long_2023}, with key signatures ranging from Poiseuille electron flow to negative non-local resistances and current vortices~\cite{narozhny_hydrodynamic_2017,lucas_hydrodynamics_2018,narozhny_hydrodynamic_2022,varnavides_charge_2023,fritz_hydrodynamic_2024,hui_hydrodynamics_2025}.
\\
\indent
In this regime, $e$$-$$e$ collisions give rise to viscosity, which relates shear stress to spatial variations in the flow~\cite{landau_fluid_1987}. Like conductivity in the Ohmic regime, electron viscosity is the key material property for hydrodynamics, governing the resistance, flow profiles and vortices probed in experiments~\cite{torre_nonlocal_2015,levitov_electron_2016,pellegrino_nonlocal_2017,guo_higher-than-ballistic_2017}. 
Its microscopic origin can be understood by considering electrons moving between regions with different flow velocities. Electrons carry momentum from one region to another and transfer it through collisions; the farther an electron travels between collisions, the greater the momentum transfer, and thus the greater the viscosity. Predicting this mechanism in materials requires detailed knowledge of band velocities and effective masses, screening and $e$$-$$e$ interactions, available scattering pathways, and the corresponding relaxation times. Furthermore, crystal symmetry can give rise to anisotropic viscosity, described by a rank-four tensor.
Existing models capture aspects of this complexity. Analytic treatments often consider circular Fermi surfaces (FS) \cite{principi_bulk_2016,torre_nonlocal_2015,levitov_electron_2016,ledwith_tomographic_2019} and are specific to the electron gas or graphene. Non-circular Fermi surfaces have been addressed with collision models~\cite{cook_electron_2019,valentinis_kinetic_2023,estrada-alvarez_anisotropic_2025}, which have also been used to describe the tomographic regime by studying the decay rate of  eigenmodes~\cite{guo_stokes_2017,ledwith_hierarchy_2019,ledwith_tomographic_2019,nilsson_nonequilibrium_2025,thuillier_ac_2026}. Yet, a generic quantitative description of viscosity in materials is still lacking, calling for a first-principles treatment of electron interactions and hydrodynamic transport.
\\
\indent
First-principles calculations have become routine for Ohmic transport governed by electron–phonon ($e$–ph) interactions~\cite{zhou_ab_initio_2016, lee_charge_2018, ponce_first_principles_2020}, typically by solving the Boltzmann transport equation (BTE) with interactions computed from density functional perturbation theory~\cite{baroni_phonons_2001} and interpolated onto dense momentum grids using Wannier functions~\cite{mostofi_updated_2014,zhou_perturbo_2021}. 
Extending this approach to electron hydrodynamics poses both conceptual and computational challenges. Crystal momentum is defined only modulo a reciprocal-lattice vector, complicating the definition of the momentum flux that determines viscosity. Moreover, the velocity gradients characteristic of hydrodynamic flow introduce spatial dependence into the BTE, seemingly requiring a computationally intractable solution in the combined position and momentum space. 
\\
\indent
Here we overcome these challenges and show a first-principles theory of electron hydrodynamics that predicts viscosity tensors in crystals. 
Using Chapman–Enskog theory, we separate the microscopic viscous response from the spatial flow profile, reducing the transport problem to a viscous Boltzmann transport equation (vBTE) that can be solved in momentum space. 
We identify the conserved momentum governing hydrodynamic flow as a collision invariant and calculate it from the kernel of the collision integral. This construction yields a momentum flux independent of the choice of Brillouin zone, which combined with $e$$-$$e$ interactions on dense momentum grids, enables a first-principles treatment of viscosity. 
By linking viscosity to electronic structure and interactions, the approach provides microscopic insight and predictive power beyond simplified models. We demonstrate this capability through accurate predictions of viscosity of graphene and the discovery of strongly anisotropic viscosity in phosphorene, arising from anisotropy in the electron effective masses and $e$$-$$e$ scattering. 
In the easy-flow direction, the predicted viscosity is approximately 10 times lower than in graphene, suggesting a promising route towards turbulent electron flow. These results establish a microscopic basis for discovering hydrodynamic regimes in conventional and quantum materials, understanding their microscopic origins, and designing fluid-like electronic transport.
 
\section*{Microscopic hydrodynamics}
\vspace{-12pt}
Following Landau and Lifshitz \cite{landau_fluid_1987}, viscosity is the manifestation of internal friction in a fluid, and is an intrinsic fluid property defined in the absence of external forces.
In a semiclassical description, the electron flow is governed by the following BTE:
\vspace{-6pt}
\begin{equation}\label{eq:BTE}
\partial_t f_{n\mathbf k}(\mathbf r,t) + \mathbf v_{n\mathbf k}\cdot\nabla_{\mathbf r} f_{n\mathbf k}(\mathbf r,t)
= \mathcal I^{ee}[f](n\mathbf k;\mathbf r,t),
\vspace{-10pt}
\end{equation}
where $f_{n\mathbf k}(\mathbf r,t)$ is the occupation of the Bloch state $|n\mathbf k\rangle$, with band $n$ and crystal momentum $\mathbf k$, at position $\mathbf r$ and time $t$, while $\mathbf v_{n\mathbf k} = \nabla_{\mathbf k}\varepsilon_{n\mathbf k}$ is the band velocity; we set $\hbar = 1$ and assume spin degeneracy.
Above, $\mathcal I^{ee}$ is the $e$$-$$e$ collision integral, derived using Fermi's golden rule (FGR) and calculated from first principles~\cite{bernardi_first-principles_2016}, using screened $e$$-$$e$ interactions within the random-phase approximation (RPA); see Methods. 
Unlike Ohmic transport~\cite{bernardi_first-principles_2016, ponce_first_principles_2020}, the BTE in Eq.~\eqref{eq:BTE} does not include an external field term, but it includes the spatial gradient, which makes it more challenging to solve than the corresponding Ohmic equation. Our approach uses Chapman–Enskog theory to remove the spatial dependence, as described below.

For an anisotropic fluid, the viscosity tensor $\eta_{abcd}$
connects the stress tensor $\sigma'$ to the velocity gradient $\partial u$ through $\sigma'_{ab} = \sum_{cd}\eta_{abcd}\,\partial_d u_c$, where $(a,b,c,d)$ are Cartesian directions. 
The shear stress is given by the part of the momentum-flux tensor linear in $\partial u$, $\Pi^{(1)}_{ab} = -\sigma'_{ab}$, connecting microscopic electron dynamics to macroscopic flow. Following kinetic gas theory~\cite{landau_fluid_1987}, one might express the momentum flux of electrons in a crystal using the crystal momentum: $\Pi_{ab} \propto \sum_{n\mathbf{k}}\mathbf{k}_a \mathbf{v}_{n\mathbf{k},b} f_{n\mathbf{k}}$. 
Although suitable for a low-energy model, this expression is ambiguous in a crystal because intervalley scattering and Umklapp processes, together with the freedom to choose the Brillouin zone and simulation cell, make $\mathbf k$ inadequate for unambiguously expressing momentum flux. We therefore introduce a momentum-like quantity $\mathbf p^C_{n\mathbf k}$, called here the hydrodynamic momentum, and construct it below as an invariant of $e$$-$$e$ collisions. 
Multiplying Eq.~(\ref{eq:BTE}) by $\mathbf p^C_{n\mathbf k}$ and summing over bands and momenta in the Brillouin zone makes the collision term vanish and gives the conservation law $\partial_t\, p^C_a(\mathbf r,t)+\sum_b\partial_b\Pi_{ab}(\mathbf r,t)=0$, which defines the momentum-flux tensor as $\Pi_{ab}(\mathbf r,t)=\langle p^C_a v_b\rangle_f$ and the momentum density as $p^C_a(\mathbf r,t)=\langle p^C_a\rangle_f$, where $\langle A\rangle_f\equiv(2/V)\sum_{n\mathbf k}A_{n\mathbf k}f_{n\mathbf k}(\mathbf r,t)$ and $V$ is the crystal volume. 
The linear contribution in $\partial u$ then gives the viscosity tensor as $(2/V)\sum_{n\mathbf k}p^C_{n\mathbf k,a}v_{n\mathbf k,b}\,\Delta f^{(1)}_{n\mathbf k}(\mathbf{r},t)=-\sum_{cd}\eta_{abcd}\,\partial_d u_c(\mathbf{r},t)$, where $\Delta f^{(1)}$ is the change in occupations linear in the velocity gradient.

\section*{Viscous Boltzmann transport equation and viscosity}
\vspace{-10pt}
Because the viscosity depends only on the linear response, we linearize the change in electronic occupations, $f_{n\mathbf k}(\mathbf r,t) = f^0_{n\mathbf k} + \Delta f_{n\mathbf k}(\mathbf r,t) + \mathcal O(u^2)$ with $f^0_{n\mathbf k}$ the equilibrium Fermi-Dirac occupations, and we combine it with the Chapman--Enskog (CE) procedure~\cite{chapman_mathematical_1991}, $\Delta f_{n\mathbf k}(\mathbf{r},t) = \Delta f^{(0)}_{n\mathbf k}(\mathbf{r},t) + \Delta f^{(1)}_{n\mathbf k}(\mathbf{r},t) + \mathcal O(\nabla_{\mathbf r}^2)$, to map Eq. (\ref{eq:BTE}) into a hierarchical set of equations.
We obtain (Methods):
\vspace{-12pt}
\begin{align}
    0 &= \mathcal J^{ee}[(-\partial_\varepsilon f^0)\,F^{(0)}]_{n\mathbf k},  \label{eq:J0} \\
    {(-\partial_\varepsilon f^0_{n\mathbf k})}\left[\left(1-P_{\mathcal{K}}\right)\left(p^C_a\,v_b\right)\right]_{n\mathbf k} &= \mathcal J^{ee}\left[(-\partial_\varepsilon f^0)\,F^{(1)}_{ab}\right]_{n\mathbf k},
    \label{eq:vBTE}
\end{align}
where $\mathcal J^{ee}$ is the linearized collision integral, $P_{\mathcal{K}}$ is the projector onto its kernel, and $\left(p^{C}_a v_b\right)_{n\mathbf{k}} \equiv p^{C}_{n\mathbf k,a} v_{n\mathbf k,b}$. In the equations above, we have defined $\Delta f^{(m)}_{n\mathbf k}(\mathbf{r},t) = (-\partial_\varepsilon f^0_{n\mathbf k})\,F^{(m)}_{n\mathbf k}(\mathbf{r},t)$, and factored the velocity gradient out of the first-order term, $F^{(1)}_{n\mathbf k}(\mathbf{r},t) = \sum_{ab} F^{(1)}_{n\mathbf k,ab}\,\partial_b u_a(\mathbf{r},t)$.
The first equation above links $F^{(0)}$ to the collision invariants and determines the hydrodynamic momentum $\mathbf{p}^C$. The second, which we call the vBTE, is a spatially independent equation for $F^{(1)}_{n\mathbf k,ab}$ that determines the viscous response.
The solution of Eq.~\eqref{eq:J0} is obtained through conservation laws following CE, while the vBTE in Eq.~\eqref{eq:vBTE} is the main equation solved numerically in this work. 
Finally, we obtain the shear components of the viscosity tensor using (Supplementary Section~\ref{sec:eta_components}):
\vspace{-4pt}
\begin{equation}
\label{eq:eta}
\eta_{abcd} (T) =-\big\langle p^C_a\,v_b\,F^{(1)}_{cd}\big\rangle_T \,,
\end{equation}
where $a\neq b$ and $c\neq d$, and the thermal average is defined as $\langle A\rangle_T\equiv\frac{2}{V}\sum_{n\mathbf k}A_{n\mathbf k}\,(-\partial_\varepsilon f^0_{n\mathbf k})$. 

This first-principles approach provides a counterpart for electron hydrodynamics to the Ohmic transport framework. Following the standard approach for conductivity~\cite{li2015electrical, zhou_ab_initio_2016, Lee2020, ponce_first_principles_2020, zhou_perturbo_2021}, we solve the vBTE either in the relaxation-time approximation (RTA) or self-consistently using an iterative approach (ITA). 
In the RTA, the first-order deviation from equilibrium $F^{(1)}_{n\mathbf k,ab}$ is proportional to the $e$$-$$e$ relaxation time, and for a circular Fermi surface at low temperature, the kinematic viscosity reduces to the kinetic gas theory expression, $\nu=v_\mathrm{F}^2\,\tau_\mathrm{F}/4$, where $v_\mathrm{F}$ is the velocity and $\tau_\mathrm{F}$ the relaxation time on the Fermi surface (Supplementary Section~\ref{sec:low_energy_nu}).
The full vBTE can also be solved iteratively as a linear system, as we implement in the ITA, using the Jacobi method with a renormalized RTA solution as the initial guess (Methods).

\section*{Electron collisions from first principles}
\vspace{-12pt}
Solving the vBTE in Eq.~\eqref{eq:vBTE} and calculating the viscosity requires $e$$-$$e$ interactions resolved across electronic bands and momenta. The corresponding screened-Coulomb $e$$-$$e$ matrix elements $W_{nn'mm'}(\mathbf{k}, \mathbf{k}', \mathbf{q})$, shown schematically in Fig.~\ref{fig:concept_workflow}a, represent scattering amplitudes between initial Bloch states $|n\mathbf{k}\rangle$ and $|n'\mathbf{k'}\rangle$ and final states $|m\mathbf{k}-\mathbf{q}\rangle$ and $|m'\mathbf{k'}+\mathbf{q}\rangle$, where $\mathbf{q}$ is the transferred momentum (Methods).  
Although calculating these interactions within the RPA is standard in the $GW$ method, viscosity calculations require dense grids for each of the three independent momenta, with hundreds to thousands of points per spatial dimension for each momentum. Direct evaluation on these grids is computationally intractable.
Following first-principles treatments of $e$–ph interactions, we separate the $e$$-$$e$ interaction into short-range and long-range contributions. We use Wannier interpolation for the short-range part and treat the long-range contribution (which corresponds to the long-wavelength limit $|\mathbf{q}|\to 0$) analytically, by developing a generalized Thomas–Fermi model that captures local-field effects (Methods).
\\
\indent
The first-principles $e$$-$$e$ matrix elements depend on three momenta and four band indices, making them challenging to manipulate. 
Direct storage of the $e$$-$$e$ interactions over the Brillouin zone would require datasets of tens of thousands of terabytes. To make the calculations tractable, we restrict the momenta to the transport energy window, select energy-conserving processes, order the Wannier-interpolation integrals for optimal scaling with momentum-grid size, and employ large-scale MPI and OpenMP parallelization (Methods and Supplementary Section~\ref{sec:computational_details}). 
Beyond electron hydrodynamics, these advances are broadly relevant to the study of transport and nonequilibrium dynamics in correlated materials~\cite{abramovitch_2024}.

\section*{Hydrodynamic momentum}
\vspace{-14pt}
As discussed above, the momentum-like invariant defining the viscosity cannot generally be identified with the crystal momentum $\mathbf k$, which is conserved only modulo a reciprocal-lattice vector. This gives rise to the conventional classification of collisions as normal or Umklapp. However, the reciprocal-lattice vector associated with a collision depends on the choice of Brillouin zone, so discarding Umklapp processes does not provide an unambiguous first-principles definition of conserved momentum. 
In addition, using $\mathbf{k}$ to define the first-principles viscosity gives results that depend on the choice of Brillouin zone and simulation cell. The band velocity is also unsuitable, as it is not generally conserved in collisions between states with different effective masses, such as those in different bands or valleys. 
\\
\indent
We adopt a more general approach, constructing the conserved momentum as a collision invariant. We focus on the simplest case, in which the collision integral has only three invariants: particle number, momentum and energy. The solution of Eq.~\eqref{eq:J0} is a linear combination of these quantities, $F^{(0)}_{n\mathbf k}(\mathbf r,t)=\delta\mu(\mathbf r,t)+\mathbf p^C_{n\mathbf k}\cdot\mathbf u(\mathbf r,t)+\delta T(\mathbf r,t)(\varepsilon_{n\mathbf k}-\mu)/T$, where $\mu$ is the chemical potential. %
From the orthogonality of the collision invariants, the hydrodynamic momentum $\mathbf{p}^C_{n\mathbf k}$ entering $F^{(0)}$ satisfies (Methods):
\begin{equation}\label{eq:hydro_mom}
\begin{aligned}
p^C_{n\mathbf k,a} &= \sum_b M^C_{ab}\,(P_{\mathcal{K}}\mathbf v)_{n\mathbf k,b}\\
((M^C)^{-1})_{ab} &= \frac{1}{n_c}\,\big\langle (P_{\mathcal{K}}\mathbf v)_a\,(P_{\mathcal{K}}\mathbf v)_b\big\rangle_T \,,
\end{aligned}
\end{equation}
where $P_{\mathcal{K}}$ is the projector onto the kernel of the linearized collision integral $\mathcal J^{ee}$, $M^C$ is a generalized cyclotron-mass tensor, and $n_c$ is the carrier density (Supplementary Section~\ref{sec:cyclotron_mass}).
The hydrodynamic momentum $\mathbf p^C_{n\mathbf k}$ defined this way is gauge invariant $-$ it is independent of the choice of simulation cell and Brillouin zone, and it defines the viscosity unambiguously, without classifying collisions as normal or Umklapp. By construction, it is conserved in $e$$-$$e$ collisions alongside particle number and energy. 
\begin{figure*}[!t]
\centering
\includegraphics[width=170mm]{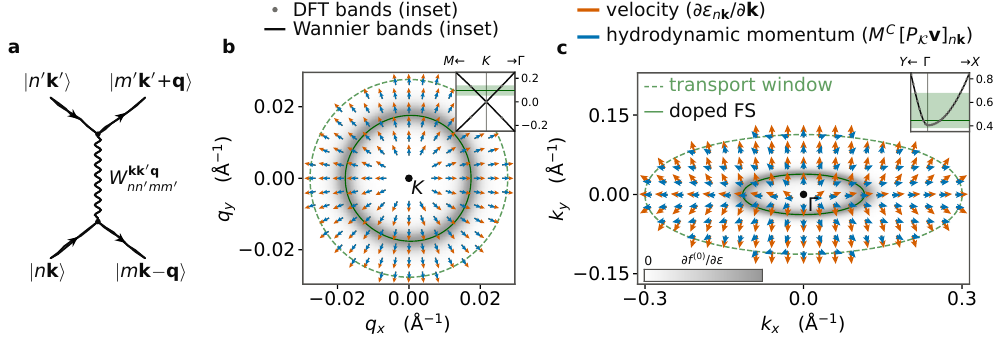}
\caption{\label{fig:concept_workflow}\textbf{Hydrodynamic momentum in graphene and phosphorene and $e$$-$$e$ interactions.}
\textbf{a}, Schematic of the first-principles screened Coulomb $e$$-$$e$ interactions, $W_{nn'mm'}^{\mathbf{kk'q}}\equiv W_{nn'mm'}(\mathbf k,\mathbf k',\mathbf q)$, entering the vBTE, which describe $e$$-$$e$ scattering amplitudes among Bloch electronic states as described in the text.
\textbf{b}, Wind chart showing the direction of the band velocity $\mathbf v_{n\mathbf k}$ (orange arrows) and hydrodynamic momentum $\mathbf p^C_{n\mathbf k}$ of Eq.~\eqref{eq:hydro_mom} (blue arrows) for the conduction band of graphene around $K$, at $100$~K and a carrier density $n_c=10^{12}$~cm$^{-2}$; the axes are $\mathbf q=\mathbf k-\mathbf K$.
The solid green line is the Fermi surface (FS) and the dashed green line the upper boundary of the energy window used for transport. The gray scale encodes $-\partial_\varepsilon f^0_{n\mathbf k}$, normalized to its maximum (bar in \textbf{c}).
Inset: band structure, with DFT eigenvalues as gray dots and Wannier-interpolated bands as black lines; the chemical potential $\mu$ is marked with a horizontal line and the shaded green band is the transport window; energies are in eV from the Dirac point.
\textbf{c}, Same as \textbf{b} for the first conduction band of phosphorene around $\Gamma$, at $100$~K and $n_c=7.0\times10^{12}$~cm$^{-2}$.
}
\end{figure*}

In Fig.~\ref{fig:concept_workflow}b,c, we show the calculated hydrodynamic momentum for electrons in graphene and phosphorene, respectively. Graphene provides a benchmark in which the viscosity has been measured and modeled extensively, whereas phosphorene illustrates the effects of an anisotropic crystal structure and Fermi surface. 
In graphene, the hydrodynamic momentum and band velocity are approximately parallel, $\mathbf p^C_{n\mathbf k}\propto\mathbf v_{n\mathbf k}$, owing to the circular Fermi surface. This alignment is broken in phosphorene, where the band velocity is orthogonal to the elliptical Fermi surface, while the hydrodynamic momentum points in a different direction. 
The case of graphene can be understood within a one-band low-energy model that neglects intervalley, interband and Umklapp scattering, as well as collisions away from the Fermi surface. With these approximations, the crystal momentum $\mathbf{k}$ measured from the Dirac point (or valley center) is conserved, and thus we expect $\mathbf{p}^C_{\mathbf{k}} \propto \mathbf{k}$. 
These conditions are approximately satisfied in graphene at low temperature, justifying the viscosity expression used in low-energy models~\cite{principi_bulk_2016} (Supplementary Section~\ref{sec:low_energy_nu}). The hydrodynamic momentum extends the treatment beyond these approximations, providing a quantitative framework for two-dimensional and bulk materials with multiple valleys, multi-band and anisotropic Fermi surfaces, and regimes where Umklapp scattering is important.

\begin{figure}[t]
\centering
\includegraphics{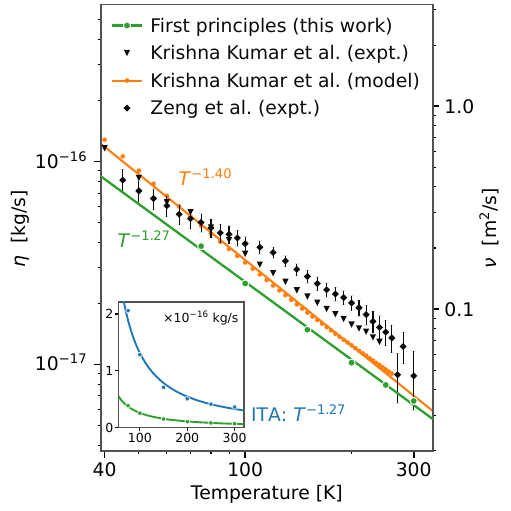}
\vspace{-12pt}
\caption{\label{fig:graphene_nu_T}\textbf{First-principles viscosity of graphene.} 
Shear viscosity $\eta$ (left axis) and kinematic viscosity $\nu=\eta/\rho$ (right axis) for electrons in graphene as a function of temperature, using logarithmic axes. 
Green circles (this work): the RTA solution of the vBTE at a carrier density $n_c=10^{12}$~cm$^{-2}$; the green line is a power-law fit to the six points, $\eta_\mathrm{RTA}\propto T^{-1.27\pm0.03}$.
Orange dots: low-energy model at the same density from Ref.~\citenum{krishna_kumar_superballistic_2017}; the orange line is a power-law fit between $40$ and $260$~K, which gives $T^{-1.40\pm0.01}$.
Black triangles are measurements at $n_c=10^{12}$~cm$^{-2}$ from Ref.~\citenum{krishna_kumar_superballistic_2017}, and black diamonds with error bars are measurements~\cite{zeng_quantitative_2024} at $n_c=0.95\times10^{12}$~cm$^{-2}$; both are digitized from the published figures.
Inset: comparison of the viscosity from RTA (green) and ITA full-vBTE solution (blue), in units of $10^{-16}$~kg/s, with their power-law fits; for the ITA results, $\eta_\mathrm{ITA}\propto T^{-1.27\pm0.08}$.
The errors on the exponents are standard errors of the fits.
}
\end{figure}

\section*{Graphene}
\vspace{-14pt}
We first calculate the viscosity of graphene and compare our results with experiments and a low-energy model~\cite{krishna_kumar_superballistic_2017,zeng_quantitative_2024}.
As mentioned above, we treat screening within the RPA, which provides accurate linewidths in graphene~\cite{das_sarma_many-body_2007,park_first-principles_2009} and was also used in the low-energy model~\cite{krishna_kumar_superballistic_2017}. 
Our calculations include intraband dynamical screening, essential for describing relaxation times in bands with linear dispersion within the transport region~\cite{polini_quasiparticle_2016} (Methods).
In Fig.~\ref{fig:graphene_nu_T}, we show our calculated RTA kinematic viscosity, which agrees well with experiments and with the low-energy model~\cite{krishna_kumar_superballistic_2017}. Because graphene is in-plane isotropic, all shear components of the viscosity tensor are approximately equal, as satisfied to within $0.4\%$ in our results.
\\
\indent
The viscosity obtained from the iterative-approach (ITA) solution of the full vBTE is shown in the inset of Fig.~\ref{fig:graphene_nu_T}. The ITA is expected to improve on the RTA because it retains the in-scattering terms needed to conserve momentum in the $e$$-$$e$ collision integral. 
For graphene, however, the ITA viscosity is approximately five times larger than the RTA result and shows poorer agreement with experiment. This enhancement originates from the iterative update, $\eta^{s+1}=\eta_{\mathrm{RTA}}+\Delta^s$, where $\Delta^s$ is the correction at iteration $s$; at 150~K, we find $\Delta^s\approx0.8\,\eta^s$, giving $\eta\approx5\eta_{\mathrm{RTA}}$ at convergence. Although the iterative solution restores momentum conservation, it provides a vertex correction to the viscosity that we evaluate only approximately $-$ here, within lowest-order perturbation theory in the screened $e$$-$$e$ interaction. 
Analogous $e$–ph transport calculations have shown that an RTA result can agree more closely with experiment through error compensation, whereas iterative corrections may require additional higher-order contributions~\cite{Lee2020}. A more accurate treatment of vertex corrections to the viscosity will be considered in future work.

\begin{figure*}[tp]
\centering
\includegraphics[width=170mm]{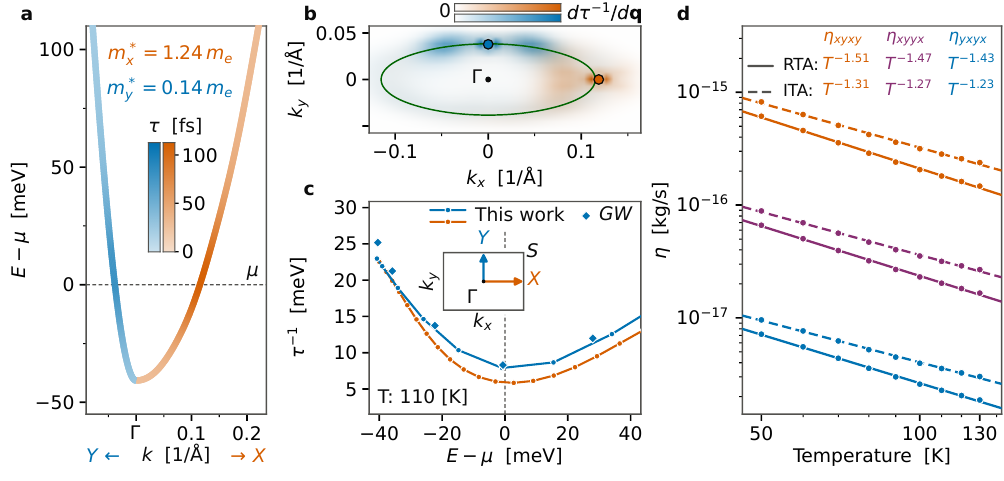}
\caption{\label{fig:phosphorene_rate_eta}\textbf{Anisotropic viscosity and $e$$-$$e$ scattering in phosphorene.} 
\textbf{a}, Anisotropic band structure: lowest conduction band along $\Gamma$--$X$ (orange) and $\Gamma$--$Y$ (blue), with energies referenced to the chemical potential $\mu$ (dashed line). 
The color intensity gives the calculated $e$$-$$e$ relaxation time $\tau$ of each state at $110$~K; 
$m^*_x$ and $m^*_y$ are the effective masses from a parabolic fit.
\textbf{b}, Elliptical Fermi surface of electron-doped phosphorene, with $\mathbf{q}$-resolved contribution to the scattering rate, $d\tau^{-1}/d\mathbf{q}$, color-coded as in \textbf{a}, for two Fermi-surface states at $110$~K (circles).
\textbf{c}, $e$$-$$e$ scattering rate near the conduction band minimum at $110$~K, shown as a function of electron energy referenced to $\mu$ (dashed line), for the same two directions, with lines to guide the eye.
Results from direct $GW$ calculations are also given for validation (blue diamonds, along $\Gamma$--$Y$)~\cite{sangalli_many-body_2019}.
Inset: rectangular Brillouin zone and high-symmetry points.
\textbf{d}, Viscosity tensor components of electron-doped phosphorene as a function of temperature, on logarithmic axes.
We show the three independent shear components $\eta_{xyxy}$, $\eta_{xyyx}$ and $\eta_{yxyx}$ with different colors.
The solid lines are power-law fits to the nine computed RTA points for each component: $\eta_{xyxy}\propto T^{-1.51}$, $\eta_{xyyx}\propto T^{-1.47}$ and $\eta_{yxyx}\propto T^{-1.43}$. The dashed lines are corresponding fits of ITA results, $T^{-1.31}$, $T^{-1.27}$ and $T^{-1.23}$ in the same order.
The standard error on the exponents is $\sim$$\pm0.02$ (Methods).}
\end{figure*}

\section*{Phosphorene}
\vspace{-12pt}
We use our quantitative approach to study the electron viscosity in phosphorene, an anisotropic two-dimensional semiconductor, which has not yet been studied in the context of electron hydrodynamics to our knowledge. In electron-doped phosphorene, we discover a large anisotropy for viscous flow along the two in-plane crystal axes. The lowest conduction band of phosphorene is parabolic and anisotropic (Fig.~\ref{fig:phosphorene_rate_eta}a), giving rise to an elliptical Fermi surface (Fig.~\ref{fig:phosphorene_rate_eta}b). 
The corresponding $e$$-$$e$ scattering rates, shown in Fig.~\ref{fig:phosphorene_rate_eta}c, differ by a factor of approximately 1.3 at 110~K for electronic states along $\Gamma$--$X$ and $\Gamma$--$Y$, the two in-plane crystal axes (also denoted as the $x$ and $y$ directions below, respectively).
Furthermore, in the small-$\mathbf{q}$ processes governing the viscosity, the transferred momentum is mostly along $\Gamma$--$X$, so states near the Fermi surface along $\Gamma$--$X$ scatter forward, parallel to their band velocity, while those along $\Gamma$--$Y$ scatter sideways, orthogonal to it (Fig.~\ref{fig:phosphorene_rate_eta}b).
\\
\indent
Figure~\ref{fig:phosphorene_rate_eta}d shows the viscosity tensor components computed from first principles at temperatures between 40 and 140~K. We report the three independent shear components~\cite{cook_viscometry_2021}: $\eta_{xyxy}$, associated with the flow gradient $\partial_y u_x$ (flow along $x$ varying along $y$); $\eta_{yxyx}$, associated with $\partial_x u_y$ (flow along $y$ varying along $x$); and $\eta_{xyyx}$, which couples the two shear directions.
Both the RTA and ITA calculations reveal a strongly anisotropic viscosity, with $\eta_{xyxy}$ and $\eta_{yxyx}$ differing by two orders of magnitude. 
\\
\indent
To understand this result, note that the first-principles RTA viscosity depends quadratically on the generalized cyclotron mass $M^C$: $\eta_{abcd}=\sum_{a'c'}M^C_{aa'}M^C_{cc'}\big\langle \tau\,(P_{\mathcal{K}}\mathbf v)_{a'}\, v_b\,(P_{\mathcal{K}}\mathbf v)_{c'}\, v_d\big\rangle_T$.
The mass tensor $M^C$ is diagonal by symmetry, and at $110$~K we find  $M^C_{xx}/M^C_{yy}\approx 8.7$. The square of this ratio, approximately 75, accounts for the factor of $\sim$80 difference between $\eta_{xyxy}$ and $\eta_{yxyx}$. In contrast, the scattering-rate anisotropy has a comparatively weaker effect, as replacing $\tau$ with its directional average changes the viscosity ratio by only 0.04\%.
\\
\indent
Experimentally, $\eta_{xyxy}$ can be probed through Poiseuille flow~\cite{moll_evidence_2016} in a channel along $x$, the zigzag direction in phosphorene, and $\eta_{yxyx}$ with a channel along $y$, the armchair direction, while $\eta_{xyyx}$ is relevant for flow around obstacles or through constrictions~\cite{jenkins_imaging_2022}, including vortices and whirlpools probed in experimental geometries~\cite{bandurin_negative_2016, levitov_electron_2016, aharon-steinberg_direct_2022, palm_observation_2024}. All three components contribute to the non-local resistance.  
Interestingly, the viscosity of graphene is bracketed by $\eta_{xyxy}$ and $\eta_{yxyx}$, suggesting that these viscosities are in a range accessible by experiments.

\section*{Discussion}
\vspace{-12pt}
We have developed a first-principles theory of electron hydrodynamics that makes viscosity a predictive material property, on the same footing as conductivity in the Ohmic regime. Two ingredients make this possible. 
The first is hydrodynamic momentum constructed as a collision invariant, which defines momentum flux unambiguously in a crystal. 
The second is a viscous Boltzmann equation that removes the spatial dependence and can be solved in momentum space with first-principles $e$$-$$e$ interactions. The effects of device geometry and momentum relaxation by phonons and defects can be included by extending this formalism. 
\\
\indent
Using this approach, we discover a viscosity anisotropy of nearly two orders of magnitude in electron-doped phosphorene. 
This result shows that crystal anisotropy can be used to shape electronic flow. In phosphorene, we estimate that the Gurzhi lengths along the armchair and zigzag directions differ by a factor of about three, which could produce vortices in strips cut along the zigzag direction, while in the armchair direction, the Reynolds number exceeds that of graphene by two to three orders of magnitude (see Methods). These results show that phosphorene is a promising platform for electron turbulence in two dimensions, motivating future experiments on this material.
\\
\indent
These findings suggest ways to refine and extend the methodology. In graphene, the iterative solution of the vBTE, which restores momentum conservation, gives a viscosity about five times larger than the relaxation-time result. This points to the need for vertex corrections beyond lowest-order in the screened interaction. In addition, incorporating $e$–ph and defect scattering into the vBTE will enable quantitative studies of tomographic transport to help establish whether it can occur in real materials and devices.
\\
\indent
Several directions appear within reach. Strongly correlated materials are promising for achieving low electron viscosity, motivating the development of treatments beyond RPA screening. More efficient representations of $e$$-$$e$ interactions can provide access to bulk materials, revealing the effects of dimensionality, Fermi-surface geometry, and interactions on viscosity~\cite{guo_hydrodynamics_2026}. 
Finally, the computed electronic structure and viscosity tensors can serve as inputs to Navier–Stokes simulations, connecting microscopic predictions to flow behaviors observed in experiments. 
Together, these advances could transform electron hydrodynamics, enabling the discovery of electronic fluids in silico and the design of their flow from \mbox{first principles.}
\subsection*{Acknowledgements}
\vspace{-14pt}
T.C. was supported by the Gary Clinard Innovation Fund and the Broadcom Innovation Fund from Broadcom Inc. I.M.S. was partially supported by an Aker Scholarship. 
This research used resources of the National Energy Research Scientific
Computing Center, a DOE Office of Science User Facility supported by the Office of Science of the U.S. Department of Energy under Contract No. DE-AC02-05CH11231 using NERSC award DDR-ERCAP0036498.\vspace{-12pt}

\subsection*{Data and code availability}
\vspace{-14pt}
This work combines publicly available first-principles codes $-$ Quantum ESPRESSO~\cite{giannozzi_advanced_2017} (DFT),  Wannier90~\cite{marrazzo_wannier-function_2024} (Wannier functions), RESPACK~\cite{nakamura_respack_2021} (RPA screening), and Yambo~\cite{sangalli_many-body_2019} ($GW$) $-$ with in-house code developed as an extension of PERTURBO~\cite{zhou_perturbo_2021} ($e$$-$$e$ interactions, relaxation times, vBTE, viscosity tensor). 
The datasets and illustrative code examples will be made publicly available before publication.
\clearpage

\bibliography{bib}

\end{document}